\documentclass{egpubl}
\usepackage{eurovis2027}

\SpecialIssuePaper         % uncomment for final version of Computer Graphics Forum, special issue
\CGFccby
\usepackage[T1]{fontenc}
\usepackage{dfadobe}  

\usepackage{cite}  % comment out for biblatex with backend=biber
\BibtexOrBiblatex
\electronicVersion
\PrintedOrElectronic
\ifpdf \usepackage[pdftex]{graphicx} \pdfcompresslevel=9
\else \usepackage[dvips]{graphicx} \fi

\usepackage{multirow}
\usepackage[table,xcdraw]{xcolor}
\usepackage{quoting}
\usepackage{caption}

\newcommand{\emily}[1]{\textcolor{red}{#1}}
\newcommand{\thomas}[1]{\textcolor{teal}{#1}}
\newcommand{\mara}[1]{\textcolor{green}{#1}}
\newcommand{\tamara}[1]{\textcolor{blue}{#1}}
\renewcommand{\emily}[1]{}
\renewcommand{\thomas}[1]{}
\renewcommand{\mara}[1]{}
\renewcommand{\tamara}[1]{}

\newcommand{\nuke}[1]{\textcolor{purple}{#1}}
\renewcommand{\nuke}[1]{}

\title[FITVis]%
      {FITVis: Shareable Fitness Intensity over Time Visualization}
      
\author[M. Solen \& T. J. Davidson \& E. Wall \& T. Munzner]
{\parbox{\textwidth}{\centering M. Solen$^{1}$\orcid{0000-0002-5191-5193}
        and T. J. Davidson$^{2}$\orcid{0000-0003-3467-6925} 
        and E. Wall$^{2}$\orcid{0000-0003-4568-0698} 
        and T. Munzner$^{1}$\orcid{0000-0002-3294-3869} 
        }
        \\
{\parbox{\textwidth}{\centering $^1$University of British Columbia, Department of Computer Science, Canada\\
         $^2$Emory University, Department of Computer Science, United States
       }
}
}
\begin{document}

\quotingsetup{vskip=-2pt}

\teaser{
 \includegraphics[width=0.94\linewidth]{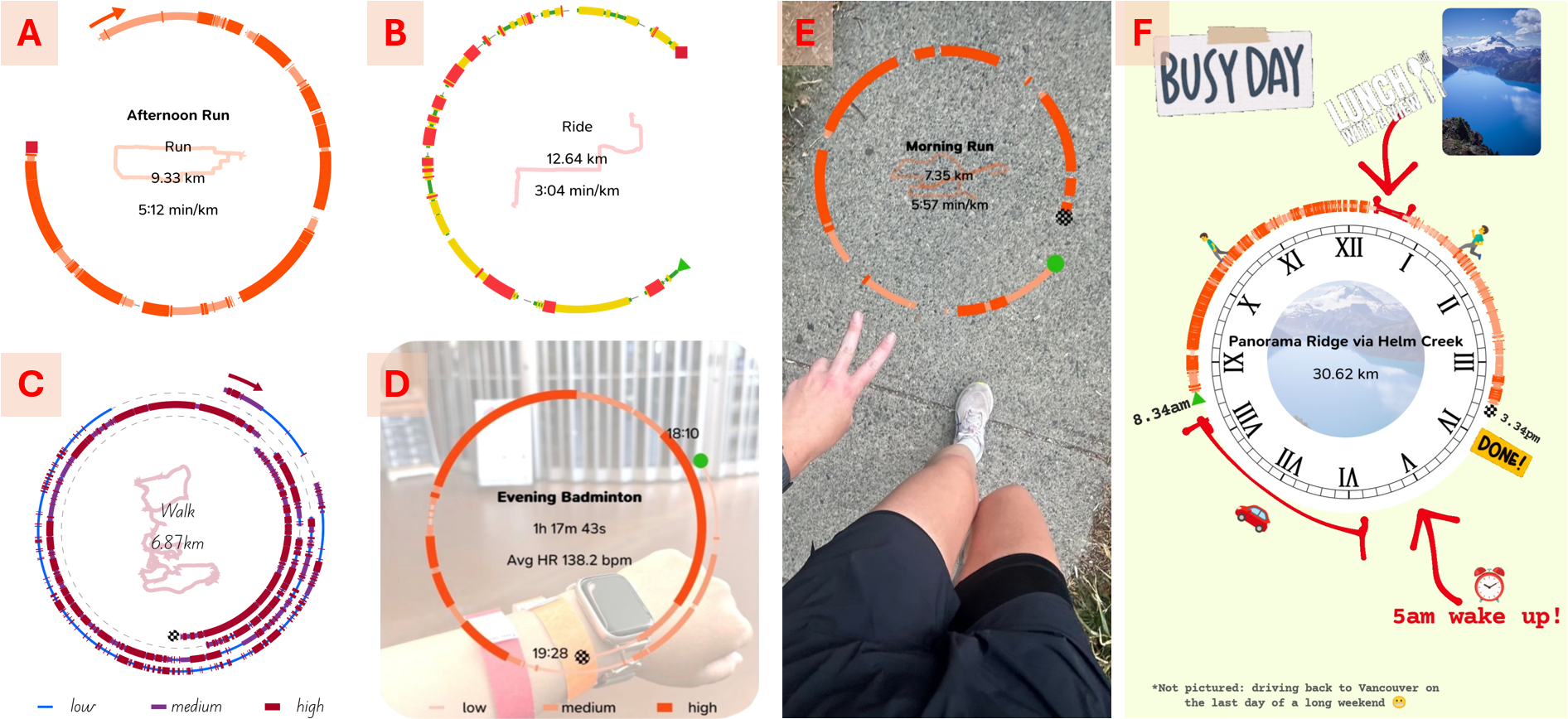}
 \centering
  \caption{Six FITVis visualization examples generated by study participants.}
\label{fig:teaser}
}

\maketitle
%-------------------------------------------------------------------------
\begin{abstract}
    When sharing data from fitness activities online, people value the ability to share representative visualizations. However, fitness data sharing apps like Strava currently mostly support the generation of shareable visualizations for activities with location data, such as a running route, with weightlifting as the sole exception. We designed the Fitness Intensity over Time Visualizer (FITVis) to fill the gap left by these tools by supporting activities where routes do not exist or are not interesting. We then deployed FITVis as a technology probe in a 3-week diary study with 13 participants. We collected journal entries and conducted interviews where we asked experiential followup questions. We used our data to validate FITVis, finding that it filled a valuable gap for our participants and that the encoding choices aligned with their mental models. We also thematically analyzed the data, resulting in observations about the value of aligning shareable fitness visualization design with the user's \nuke{identity and }activity experience.
%-------------------------------------------------------------------------
%  ACM CCS 1998
%  (see https://www.acm.org/publications/computing-classification-system/1998)
% \begin{classification} % according to https://www.acm.org/publications/computing-classification-system/1998
% \CCScat{Computer Graphics}{I.3.3}{Picture/Image Generation}{Line and curve generation}
% \end{classification}
%-------------------------------------------------------------------------
%  ACM CCS 2012
%   (see https://www.acm.org/publications/class-2012)
%The tool at \url{http://dl.acm.org/ccs.cfm} can be used to generate
% CCS codes.
%Example:
\begin{CCSXML}
<ccs2012>
   <concept>
       <concept_id>10003120.10003145.10003147.10010923</concept_id>
       <concept_desc>Human-centered computing~Information visualization</concept_desc>
       <concept_significance>500</concept_significance>
       </concept>
 </ccs2012>
\end{CCSXML}

\ccsdesc[500]{Human-centered computing~Information visualization} 
\end{abstract}  
%-------------------------------------------------------------------------
\section{Introduction}

The popularity of social media and the availability of data has naturally led to an increase in social visualization sharing. Games such as Wordle and popular apps like Spotify, Steam, and YouTube have all implemented visualization-based features to support the sharing of per-activity, per-day, or per-year data summaries. One particularly popular form of data to share, likely due to the availability of data and dedicated sharing platforms, is fitness data.

Strava is one popular tool for sharing fitness data that has existed since 2009 and has 180 million users \cite{sun2017utilizing, couture2021reflections, strava2025tech}, although other apps like Garmin Connect, FitBit, and Apple Health share similar features. These apps typically record or import exercise data and generate reports and visualizations, which users can then share on the apps' internal social media platforms or export to others. These visualizations are a crucial component of fitness data posts because they can increase visual appeal and provide a sense of real-ness by showcasing fine-grained data about the activity \cite{solen2026just}. Most often, people look at the visualizations included in a post's thumbnail or which are included in generated media intended to be shared outside the platform, but these visualizations are limited. In these thumbnails, Strava currently supports visualizations showing location data like route maps or geographic heat maps, and also which muscle groups were exerted during weightlifting activities. However, activities such as boxing, indoor volleyball, and climbing have no visualizations in the post thumbnail, only textual and numerical data. While there are additional detailed dashboards associated with different activities in Strava, many users do not frequently look at others' post dashboards, and these dashboards are not designed to be easily shared outside the platform \cite{solen2026just}.

We designed the Fitness Intensity over Time Visualizer (FITVis) to fill this gap in shareable visualizations that goes beyond route-based sports. FITVis is a web-based tool that uses Strava data to generate shareable visualizations which users can customize in terms of encoding through choices on data and visual range as well as stylistically through options such as colour schemes, fonts, and explanatory text and markers. It uses time-stamped heart rate, pace, and cadence to visualize intensity over the duration of an activity. We deployed FITVis as a technology probe \cite{boehner2007hci} in a diary study \cite{rieman1993diary}, where 13 participants used FITVis for three weeks, submitting journal entries any time they posted an activity on any social media platform, and then participated in reflective interviews. We  use the data from this study to evaluate the design of FITVis, finding that it satisfies many participant desires for sharing fitness data and aligns with their mental models of their activities. We also thematically analyze the data \cite{braun2019reflecting}, from which we find that aligning the design of shareable fitness visualizations with the user's \nuke{identity and }experience during the fitness activity greatly increases user satisfaction, supports expressivity, and can even trigger real-world behaviour change. We conjecture that these findings may apply to the design of shareable visualizations more broadly. 
% \begin{itemize}
%     \item People change their real-world behaviour to influence their shareable visualizations
%     \item Aligning the visual encodings of shareable visualizations with user experiences increases interest in sharing
%     \item Providing stylistic customization options supports users in expressing themselves and increasing post novelty
% \end{itemize}

The primary contributions of this paper are the design, implementation, and evaluation of FITVis and the results of our thematic analysis. Our secondary contribution is the codebook from the thematic analysis of the diary study and the codes associated with the journal entry screenshots submitted by participants.

\subsection{Positionality}

The first two authors of this paper are embedded in fitness communities where fitness data sharing and the use of apps like Strava is common. They are also researchers in related fields of communicative visualization and personal informatics. These connections lead to pre-existing familiarity, ideas, and beliefs about this research topic, which supports the project by enabling the identification of the gap in visualization tools, supporting the design process, and providing access to and trust with study participants. However, these preconceptions can also introduce bias around design choices, data collection, and data analysis. We address our concerns about bias using bracketing methods such as journaling, memoing, and frequent group discussion \cite{tufford2012bracketing}.

%%%%%%%%%%%%%%%%%%%%%%%%%%%%%%%%%%%%%%%%%%%%%%%%%%%%%%%%%%%%%%%%%%%%%%%%%%%%%%%%%%
\section{Related Work}

We review related work in the areas of social sharing of fitness data, personal informatics tools.

\subsection{Social Sharing of Fitness Data}

Prior research has focused on the use of Strava and its social media ecosystem to investigate user behaviour and the impact of the application on users' behaviour, finding that Strava has a generally positive effect on a user's relationship with sports \cite{evgenieva2024strava}. This relationship is especially positive when users receive validation and support from others on their posts \cite{franken2023kudos}. Strava acts both as an online meeting place for groups who originally met in person, and facilitates its own community \cite{smith2014mobile, rivers2020strava}. As with any community, some people can feel left out, especially when they perceive themselves as being less fit than others \cite{westlake2020if}. Members of these communities report a feeling of missing out when they do not post about an activity they did \cite{smith2014mobile}, which is compounded with a social pressure to post all activities \cite{wozniak2017soil, russell2023if}. This literature informs us about our study population and provides additional motivation for the need of tools to support posting.

The most similar work in this realm is the exploratory study on Fitness Data Visualization Sharing, conducted by the same set of authors as this paper \cite{solen2026just}. We call this previous paper the \textit{FDVS} paper below. That work involved interviewing 18 individuals who share their fitness data online to investigate lower level design decisions of fitness data posts. The primary finding was a set of three themes prevalent in the fitness data sharing context which may also be relevant elsewhere: (i) visualization of activity data acts as proof that an activity happened, with many who view the post not analyzing the visualizations deeply; (ii) there is a tension between expressing individuality and conforming to cultural norms and social pressure when designing posts; and (iii) there is a complex tradeoff between effort to post and desire to post that influences posting frequency. It also discussed design implications, including the need for more visualization support, for stylistic visualization design options, and for posting to remain as seamless as possible. The FDVS paper heavily informs our design and study, and identifies the gap which we now seek to address via FITVis and our diary study.

\subsection{Personal Informatics Tools}

Researchers have developed and studied personal informatics tools in a variety of domains, including health \cite{shin2017health}, finance \cite{kaye2014money}, and location \cite{lindqvist2011m}. Some researchers have also developed fitness personal informatics tools \cite{liu2022health, zacheo2023fityou}, while others have explored current uses of industry-developed tools like Strava, Apple Health, Garmin Connect, and FitBit \cite{wang2017examination}. However, this research focuses on the use of these tools for analysis, leaving a gap in the study of sharing functionality.

Yarn and SnapPI are two notable exceptions that were both designed to support data sharing. Yarn is a tool for telling stories based on data to meet user goals \cite{epstein2020yarn}. In evaluating Yarn, Epstein et al. found that users liked visual data formats over numerical or textual ones. They also faced a challenge which we find informative: the strict templates enforced by Yarn constrained user creativity.
Wang et al. designed SnapPI to help users create data-driven stickers to include in ephemeral posts on Snapchat \cite{wang2022snappi}. Some of these stickers were health and fitness related, making this research particularly relevant to ours. The SnapPI authors find that playfulness in sticker design made it more fun for users to share, and easier for users to use the stickers to start conversations. The users customized their stickers differently for the different audiences that they share for, but also made sure to align with the norms of Snapchat. One limitation they mention that is relevant to our study design is that their 2-week deployment may have been too short to assess whether novelty wears off in the long term. Neither Yarn nor SnapPI are visualization tools for sharing on fitness data platforms, but their findings are particularly informative to our design and study.

%%%%%%%%%%%%%%%%%%%%%%%%%%%%%%%%%%%%%%%%%%%%%%%%%%%%%%%%%%%%%%%%%%%%%%%%%%%%%%%%%%
\section{FITVis Design}

We discuss the design process, the format of the Strava data used by FITVis, the design of FITVis, and our design rationale.

\subsection{Design Process}

Our design was largely informed by the FDVS paper \cite{solen2026just}. The first and second author took significant time to reflect, including in between interviews, during the analysis, while iterating on FDVS paper writing, and after submission. Based on this reflection and discussions with the other authors, we decided to address the gap proposed by the previous study: visualization for activities that does not rely on location data. We also decided to provide options for stylistic customization and to make FITVis as seamless to use as possible given the limitation of not being integrated with any existing fitness data sharing app.

Our ideation on the design of the tool was informed by Fu and Stasko's Designing as a Domain Expert (DaDE) guidelines \cite{fu2023hoopinsight}. We initially spent multiple weeks brainstorming different designs for different sports. However, as these design ideas began to solidify, %and we struggled to find hardware and software that could support the collection of the necessary data, 
we realized that all of our designs used data that correlated significantly with intensity and time. This realization led to convergence around one design idea: when a user was most active during the activity. Focusing on this one idea also enabled us to better support comparison between sports and decrease the amount of necessary sport-specific data.
\thomas{Similarly here to my previous comment, I understand wanting to be descriptive in this section but I think it can be condensed a lot and maybe slightly less narrative?}\mara{I added to this specifically because Andrew made it sound like we just came up with the design in one session and called it a day.}
\tamara{middle ground, trimmed a bit}

This reflection, discussion, and ideation resulted in two high-level decisions about data. First, time is a core data type recorded by many devices, and intensity can be computed using a variety of metrics like heart rate or pace, at least one of which would always be available independent of the user's recording device and platform, so we decided to visualize time and intensity. Second, Strava has a large user base and an accessible API that returns a consistent data format independent of sport or recording method, so we decided to base our design on Strava data.

We then spent multiple weeks internally discussing different potential designs, with the first author developing a prototype as the discussion converged. We further refined the prototype, resulting in the version one (V1) design of FITVis. We also implemented additional features based on preliminary design feedback from the first half of the diary study, which we deployed as version 2 (V2).

\begin{figure}
    \centering
    \includegraphics[width=\linewidth]{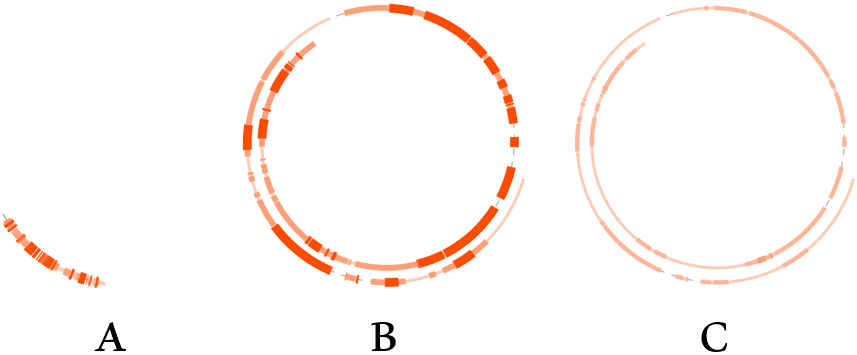}
    \caption{Three examples of the base FITVis visual encodings, for the same activity of a volleyball session starting at 6:17pm and lasting 99 minutes. (A) \textit{Relative intensity} using the \textit{hour-hand position} for angle encoding. (B)  \textit{Relative intensity} using the \textit{minute-hand position}. (C)  \textit{Heart rate zones} using the \textit{minute-hand position}.}
    \label{fig:base}
\end{figure}

\subsection{Strava Data}

Strava's data format has multiple tiers, three of which are pertinent to FITVis. First is the individual's profile, which we use to retrieve their heart rate zones, 1 being the lowest zone and 5 being the highest, since different individuals have different heart rate ranges. The profile also reveals the second tier of data: a list of the individual's recorded activities. Each activity has a variety of data, metadata such as activity title, date and time, and sport type as well as numerical summary statistics such as average pace, average heart rate, distance, and moving time. Each activity then points to the data in the next tier: activity streams. A stream is an N-sized array of individual measurements of a specific metric, with N being the number of tracked time points during the activity. 

We use five of the streams: time passed in seconds, location, heart rate, pace, and cadence. Heart rate, pace, and cadence \cite{tudor2018fast} are all positively correlated with intensity, and we use time passed to calculate line length and location to generate a route map. We had hoped to retrieve other data that Strava shows in-app, such as elevation and calories burned, but they were not available using the Strava API at the time of development. We denote the number of available streams with M, as not all sports record all streams. Since the streams all have the same length, and each index corresponds to the same time point across all streams, we then combine the M separate N-sized streams into a single N-sized array of objects with M attributes.

\subsection{Design}

FITVis is hosted as a website. After receiving authentication to access Strava data, it displays a description of the tool and the user's ten most recent activities. For each activity, FITVis shows the sport type, Strava activity title, and the activity date. The user can progressively load more activities. Upon selecting an activity, a number of customization options, a visualization of the activity intensity over time, and a button to download the visualization all appear. The user may customize the visualization and then download it from the web portal so that they can upload it to Strava or otherwise incorporate it into a social media post.

The base visualization of FITVis, shown in Figure~\ref{fig:base}, displays the \textit{intensity} of an activity over the \textit{duration} of the activity using a line with varying thicknesses and colours that spirals inwards in a clockwise direction. The encoding can be customized in many ways.

FITVis has two options for intensity: relative intensity, based on a custom algorithm that summarizes multiple metrics, and heart rate zones, a well-established metric with five zones numbered one through five from least to most intense \cite{povea2018practical}. FITVis encodes the chosen intensity metric using the thickness of the line, with thicker meaning more intensity, and the colour of the line, with certain hues or higher saturation meaning more intensity. Angular position along the curve represents time based on the minute or hour hands of a standard 12-hour clock. For the minute-hand encoding, one completed circle corresponds to one hour of activity and the starting angle represented the minute of the hour at the start of the activity, as shown in Figures~\ref{fig:base}-B and~\ref{fig:base}-C. For the hour-hand encoding, one completed circle corresponds to twelve hours and the starting angle represents the amount of time since 12am or 12pm, whichever was most recent, as shown in Figure~\ref{fig:base}-A. \thomas{I think that you can condense the writing above significantly - happy to have a go at this but brain slowing down}\mara{Got a complaint that it wasn't clear enough before, so I'm hesitant to remove any detail.} These two options allow for FITVis to use the same design for both long and short activities. The line spirals inwards if the activity is long enough to necessitate it; otherwise, it creates a partial circle.

Figure~\ref{fig:heatmap} shows the full set of options in the style of the FITVis interface, and Figure~\ref{fig:teaser} shows many different examples of FITVis outputs. Appearing first is the option of relative intensity or heart rate zones. FITVis redundantly encodes intensity using colour, and the user may choose the colour scheme out of four options. They may choose to show a legend for the intensity bins, as shown in Figures~\ref{fig:teaser}-C and~\ref{fig:teaser}-D, and whether to use the minute or hour hand for the time encoding. FITVis can also add descriptive symbols and text to the visualization to indicate start and end points of the line, start and end times, and when laps, such as the times at which they completed a kilometre, occurred. 

Users can also choose to include other information or design components which are not directly tied to the base encoding. They can include multiple types of high-level activity information, specify the units in which the distance and speed are displayed, add additional media into the centre of the spiral, and choose whether the background should be transparent, white, or a photo.

We implemented FITVis using D3.js and fetch user data using the Strava API. User data is only stored in the browser. FITVis uses cookies to store access tokens, enabling one-time authentication and allowing persistence of users' customization choices to enable one-time styling. FITVis is available as a live demo at \href{https://marasolen.github.io/fitvis/}{marasolen.github.io/fitvis} and as open source at \href{https://github.com/marasolen/fitvis}{https://github.com/marasolen/fitvis}.

\subsection{Design Rationale}

Our reflection and ideation on the FDVS paper \cite{solen2026just} heavily informed our design. We aimed to create a tool that could generate visualizations which acted as proof that a fitness activity was real, which we interpreted as being clearly generated using fine-grained data. To narrow our scope, we decided to target one of the gaps which we had previously identified: activities without location data, such as indoor sports, or with less interesting location data, such as track runs. The Strava API and the cookies which retained user choices enabled us to make FITVis as seamless and easy to use as was feasible. We chose to use lines with end markers and activity detail text to align with the aesthetic of the shareable designs that Strava and other fitness apps generate.

We chose to use radial position encodings for four reasons. First, we wanted to align our encoding with the most common type of visualization shared on Strava: route maps and route outlines. The spiralling radial design allows the line to curve around and nearly connect back to the starting point, which is reminiscent of routes which return to their starting point.\thomas{although our lines don't actually connect back to the starting point? Unless you do a perfect 1 hour activity - would consider rephrasing this around it just being a path - like the routes, and not so much about the connection back to the start}\mara{toned it down to "nearly" but I think the near connection is a key thing.} Second, we wanted to encode the start and end times of the activity in addition to its duration, and using a radial layout allowed us rely on well-known clock hand positions to do so without requiring an explicit axis or label. Third, temporal data over hours or half days is periodic, and the spiralling radial design highlights this element of the data \cite{weber2001visualizing}. Fourth, previous work in visualization has compared linear and radial layouts, finding that, despite being harder to read, radial layouts are more engaging \cite{borkin2013evaluation, waldner2019comparison}.

Finally, we spent considerable time discussing which customization options we should make available. The FDVS paper findings suggest that it is important to avoid overwhelming participants with too many options, but do not provide more specific guidance on how many options is overwhelming. In V1, we included 9 groups of choices, based on internal discussion of what components we felt were necessary to increase understanding of the visualization without being particularly overwhelming to our future users. In V2, we added 4 more groups of options based on participant requests, counting on the incremental nature of the roll-out to avoid user overwhelm. 
\thomas{Would consider cutting this last bit after the comma - I think you are going to go on at some point to address this so I'm not sure it is necessary here}\mara{No, it doesn't actually come up again because people complained about it being in discussion so we decided to move it here.} 
%which we did not suspect would be overwhelming due to the incremental roll-out.

%%%%%%%%%%%%%%%%%%%%%%%%%%%%%%%%%%%%%%%%%%%%%%%%%%%%%%%%%%%%%%%%%%%%%%%%%%%%%%%%%%
\section{Study Process and Methods}

We use FITVis as a technology probe in a diary study. Technology probes are low-fidelity applications created to collect data on user behaviour, rather than to form a prototype of a future feature-complete tool \cite{boehner2007hci}. Technology probes, along with cultural probes and cognitive probes, have become popular in HCI \cite{boehner2007hci}, and more recently in visualization \cite{pena2025uncertainty, leon2024talk, zhou2023here}. The diary study method enables us to collect more realistic data than a shorter-duration method like an interview study, since users actually use the tool over a period of time and across multiple activities. We chose a duration of 3 weeks to capture early novelty wear-off and changes in opinions based on familiarity while avoiding study burnout.

\subsection{Data Collection}

We recruited participants for this study using a flyer that we distributed online on social media and professional messaging platforms. We also asked others to re-share the flyer to their followers and in other online social groups. The flyer briefly described the study and included a QR code and link to an online survey for individuals to express interest. Our inclusion criteria required users to use Strava, typically post about their fitness activities at least twice a week, be fluent in English, and be at least 19 years old. 

We received 18 responses to the participant interest survey. All respondents met our inclusion criteria and were invited to participate, and 13 of them replied to our email invitations. We deemed 13 participants to be enough to collect adequate data based on prior literature which described 12 participants as enough to reach saturation in an interview study \cite{guest2006many}, and the fact that our diary study would involve more data collection than an interview study alone. We compensated each participant with a \$75 CAD gift card.

The diary study had three parts: a setup interview, a journal entry collection period, and a follow-up interview. Figure~\ref{fig:timelines} shows the dates of the activities associated with the submitted journal entries for our 13 participants.

We received consent to take part in the setup interview by email prior to meeting. During the setup interview, we first verified that participants could access and use FITVis and the survey that we used to collect journal entries, troubleshooting problems and answering any questions along the way. We then described FITVis and the goals of the diary study and answered any questions they had about the research. Finally, we asked for consent to participate in the journal entry collection part of the study and scheduled when the participants would begin collecting journal entries. Since these interviews were primarily to verify functionality of the various study instruments, we did not include them in our data analysis.

The journal entry collection stage lasted three weeks per participant. We encouraged participants to use FITVis any time they shared an activity, permitting them to customize and incorporate the visualizations however they wanted. After making each post, we asked participants to write a journal entry, implemented via a Qualtrics survey with explicit multiple-choice and text-entry questions about their experience and a place to upload screenshots of their posts. It was not mandatory for participants to incorporate a FITVis visualization into every single one of their fitness posts during this time;  we asked them to fill out the survey even if it was not used, to describe why they did not want to incorporate it.

Towards the end of each participant's journal entry collection period, we requested consent to participate in the follow-up semi-structured interview. Our interview protocol first involved thanking participants for completing their journal entries and asking for their ages and genders. The second stage of the protocol involved questions about their overall experiences with FITVis, how well they felt the visualizations aligned with their activities, whether they liked the included information and aesthetic, whether the V2 features changed how they felt, and how using the tool changed their experience and behaviour. The final phase centred around how they thought FITVis and other fitness data visualization tools could be improved or designed in the future. Figure~\ref{fig:timelines} shows our participants' demographics and details about their journal entries.

\subsection{Data Analysis}

Our data analysis involved three types of data: multiple choice responses from the journal entries, post screenshots from the journal entries, and open-ended text from the journal entries and follow-up interview transcripts. We analyzed the first two types of data separately. For the multiple choice responses, we simply computed descriptive quantitative statistics. For the post screenshots, we coded them based on whether they used FITVis or not, whether they were valid or not, and what customization options they chose if they included a FITVis visualization. We deemed some screenshots invalid as they were either illegible, with the FITVis components too small or blurry to code or unavailable, with the uploaded file being created for a different activity. We then computed the percentage of valid screenshots that included FITVis visualizations that used each of the customization options.

Finally, we conducted thematic analysis on our open-ended text data and the quantitative results of our multiple choice response and screenshot analysis \cite{braun2019reflecting}. The first author began by familiarizing herself with the data by reading the text data and conducting the previously-described quantitative analysis. During the familiarization phase, she wrote a series of memos based on the data and what seemed most interesting. She then grouped these memos into codes and themes. Once she had an initial version of the results, the full author group began discussing them both asynchronously over message and email and synchronously during weekly meetings, leading to further refinements in structure and wording. The final results comprise an assessment of FITVis in meeting our design goals and the posting goals of our participants as well as three themes around shareable visualization.

We include our codebook and statistical analyses in supplemental materials. We do not share the journal entries or interview transcripts to maintain the anonymity of our participants.

\subsection{Study Limitations}

Our study's inclusion criteria required heavy use of Strava: at least two posts per week. Due to this requirement, our participants were likely individuals who were quite interested in looking at and sharing their data, and who want more ways to do so. This population may not represent the broader pool of Strava users, and future work could investigate how much broader populations, such as more casual users, use FITVis. In our study, we focused on the perspectives of those who share the visualizations, and we did not explicitly study how viewers would respond to FITVis. Because of this limitation, we do not know how effective FITVis is in terms of accurately communicating what sharers intended to share. We also did not study how people using FITVis in a community where use of the tool was common would respond, so we do not know how broader familiarity with the tool would influence our results. Finally, our study duration of 3 weeks is likely not enough to study the full effect of familiarity gain and novelty wear-off; nevertheless, we still discuss findings related to these topics based on what did emerge from our data.

% \begin{table}[]
%     \centering
%     \begin{tabular}{l|l|l|l|l|l}
%         P\# & Age & Gender & \# JE & MCS & \# Sports \\ \hline
%         P01 & 64 & F & 18 & Running & 3 \\
%         P02 & 67 & M & 17 & Cycling & 3 \\
%         P03 & 29 & F & 20 & Volleyball & 5 \\
%         P04 & 23 & M & 14 & Running & 2 \\
%         P05 & 24 & F & 17 & Badminton & 5 \\
%         P06 & 28 & F & 10 & Running & 2 \\
%         P07 & 30 & M & 11 & Running & 2 \\
%         P08 & 61 & M & 19 & Running & 4 \\
%         P09 & 42 & F &  9 & Weightlifting & 3 \\
%         P10 & 40 & M & 18 & Running & 5 \\
%         P11 & 26 & F & 11 & Running & 6 \\
%         P12 & 32 & F & 18 & Weightlifting & 5 \\
%         P13 & 27 & F & 14 & Running & 4
%     \end{tabular}
%     \caption{The demographics and submission counts of our diary study participants. \# JE = number of journal entries submitted. MCS = most common sport based on submitted journal entries.}
%     \label{tab:demographics}
% \end{table}

%%%%%%%%%%%%%%%%%%%%%%%%%%%%%%%%%%%%%%%%%%%%%%%%%%%%%%%%%%%%%%%%%%%%%%%%%%%%%%%%%%
\section{Study Results}

We summarize our data sources and describe our quantitative results, then discuss evaluation of FITVis in terms of our design goals and the posting goals of the participants. We then describe our three themes, which we support using data from all sources. Quotes are attributed to participant numbers, and we denote whether the quote came from a journal entry or the follow-up interview using ``-J'' and ``-I'', respectively, after the participant number.

\subsection{Data Sources Overview}

The follow-up interviews total just under 4 hours, averaging about 18 minutes per interview. The total word count of these interviews is over 36000 words, with a median of 2734 words per interview. 

We received 196 total journal entries. Each participant submitted a median of 17 entries and activities within the three week period, indicating that our participants were likely consistent exercisers and Strava power users. The entries have three types of data: responses to three multiple choice questions, screenshots of posts, and text responses to five open-ended questions about how they felt using FITVis. 93\% (184/196) of the entries included FITVis visualizations, of which 86\% (159/184) were legible; of those, 53\% (84/159) came from V2. The journal entries together consisted of about 8300 words, with an average of about 42 words per journal entry. Figure~\ref{fig:timelines} describes when the activities associated with the journal entries happened along with details about those journal entries, split by participant. This figure shows that all participants filled out many journal entries and that their activities were generally spread throughout the 3-week period.

In the journal entries, participants reported 15 different sports. Running was the most popular, followed by cycling, and then swimming. The remaining set of sports was diverse. We suspect that running, cycling, and swimming are the most popular because Strava has more features for these location-enabled sports compared to others, and also because they are globally some of the most popular \cite{ipsos2021global}. All journal entries except for one described activities posted on Strava, with the non-Strava activity being posted on Instagram. Three activities that were posted on Strava were also posted on other social media.

\begin{figure}[t]
    \centering
    \includegraphics[width=0.78\linewidth]{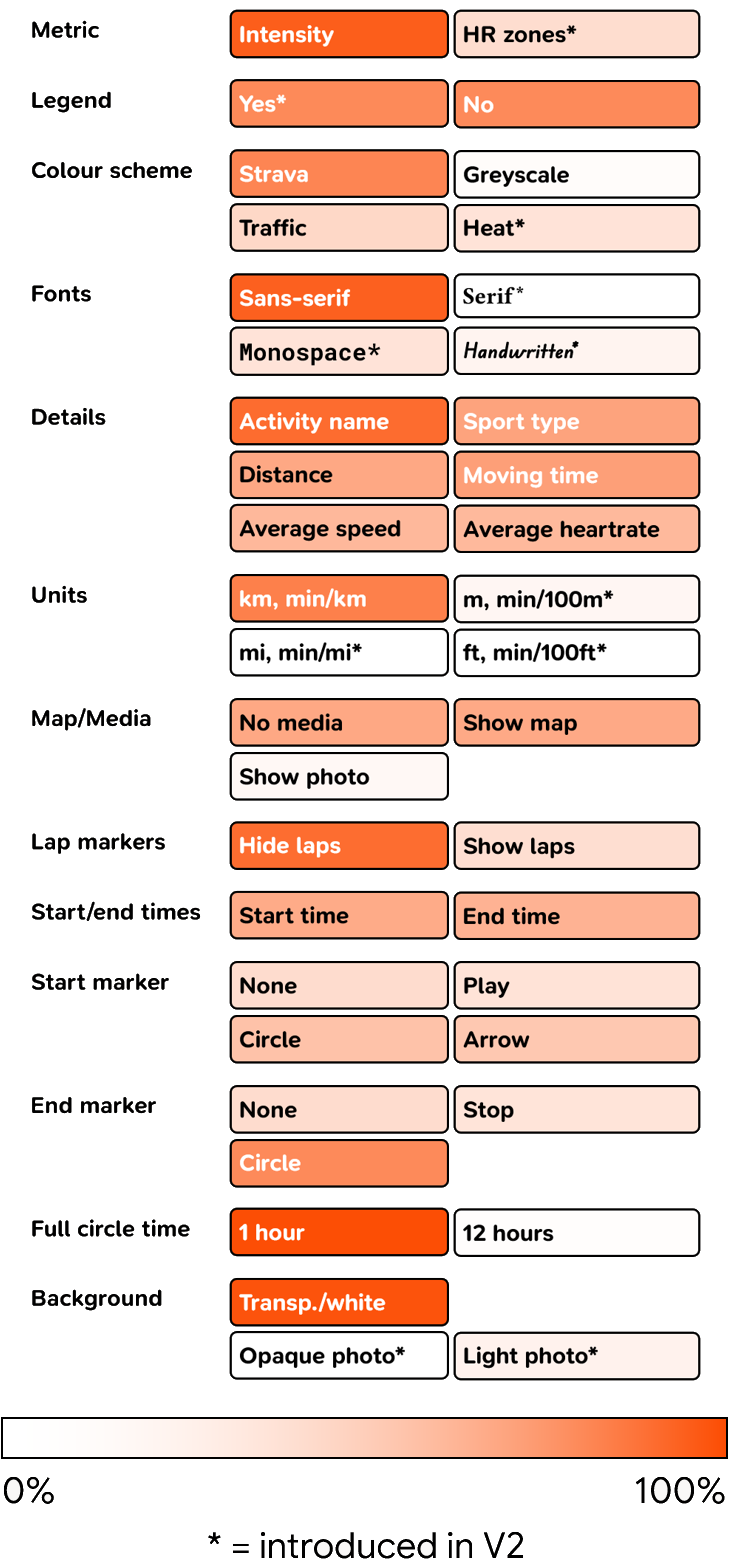}
    \caption{Heatmap showing the percentage of participant screenshots each FITVis feature was used in,  styled like the FITVis interface. Features implemented in V2 had their percentages computed out of 86, the number of screenshots taken while V2 features were available. For single-choice options, the first choice listed is the default. For multi-choice options, there are no options selected by default. See supplemental materials for per-participant versions.}
    \label{fig:heatmap}
\end{figure}

Figure~\ref{fig:heatmap} shows which customization options were most popular. Two options allow multiple selections: details and start/end times. We calculated usage percentages out of the number of screenshots where each option was available, so that V1 features were calculated out of 159 and V2 features out of 84. We see that nearly all of the options were used, with the serif font, imperial units, and opaque background photo being the only options not used in any journal entry. We also observe different distributions within each group of options. For example, the details options are somewhat equally used, while the vast majority of participants chose to use the minute clock hand rather than the hour clock hand.
Supplemental materials include per-participant heatmaps documenting their use of these options.

% \begin{figure}[t]
%     \centering
%     \includegraphics[width=1\linewidth]{figures/heatmaps.png}
%     \caption{Per-participant heatmaps based on Figure~\ref{fig:heatmap}. See supplemental materials for full size figures.}
%     \label{fig:heatmaps}
% \end{figure}

\begin{figure*}
    \centering
    \includegraphics[width=\linewidth]{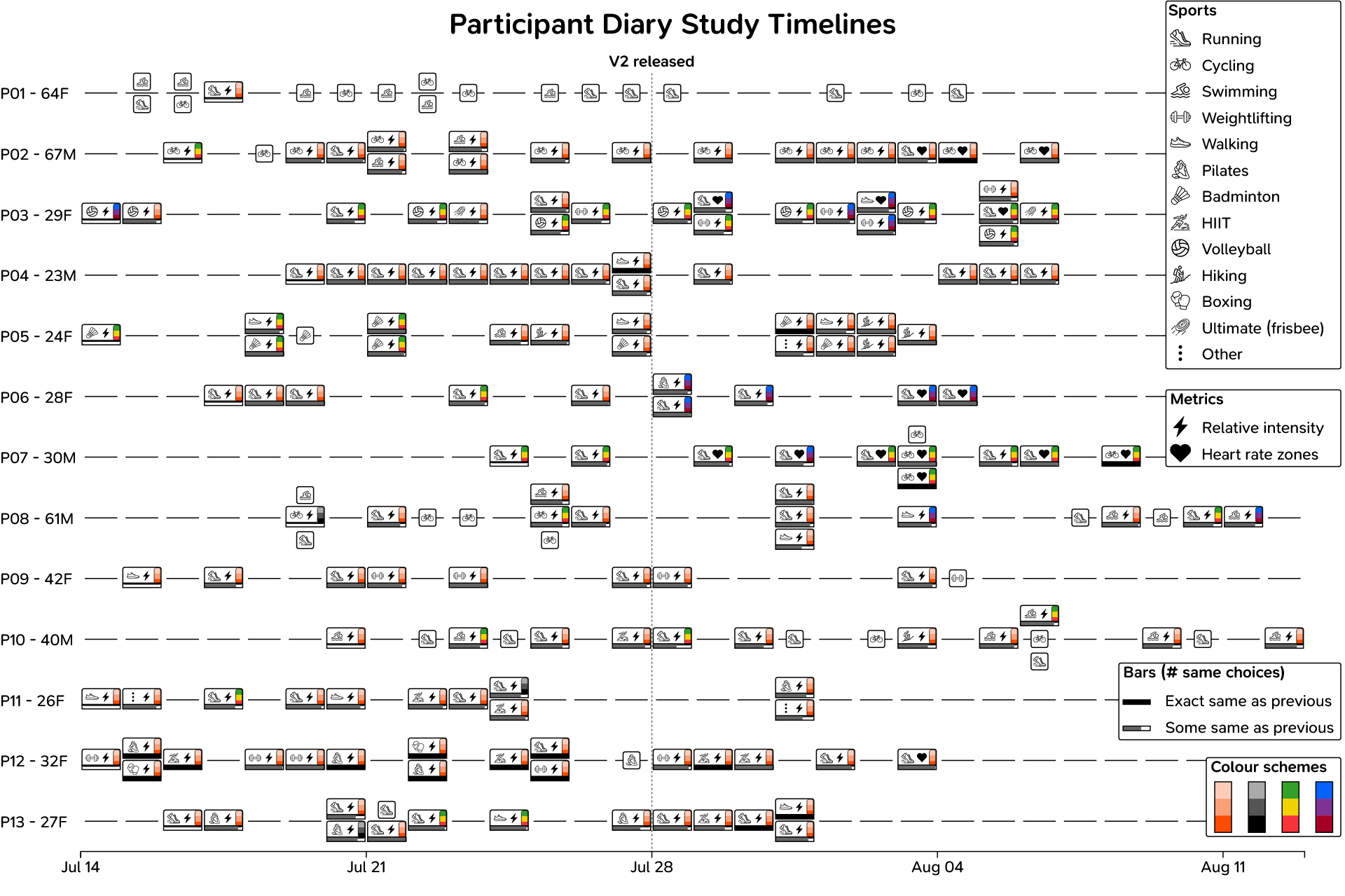}
    \caption{Timing of each participant's submitted journal entries, each represented by a rectangular glyph.  For legible screenshots, the leftmost symbol represents the sport, the middle symbol shows if they used relative intensity or heart rate zones, and the colours on the right indicate the chosen colour scheme. The length of the bar below the glyph shows the proportion of choices unchanged from the previous legible entry, colored grey if some differed and black if all choices were identical. For illegible screenshots, only the sport is shown with a smaller glyph. Days without entries are marked with dashes.\\{\tiny Sports icons are from users Smashicons, Magnific, Icon Box, photo3idea\_studio, Ains, gravisio, hamzaafzalrao, andinur, Icon Mela on Flaticon.}}
    \label{fig:timelines}
\end{figure*}

\subsection{Design Evaluation Results}

Most participants liked the general encodings used by FITVis. They explicitly compared FITVis to Strava's other visualizations, for example noting that the way FITVis enables them to see heart rate zones at each time point was, at times, more useful than seeing the total amount of time spent in each heart rate zone. Some of the customization options were also popular, such as the ability to embed routes and images in the visualization. Our participants overall found that FITVis' visualizations were visually appealing, fast to interpret, and useful for providing a quick summary of an activity or their fitness level. Many participants made comparisons with the visualizations in Strava: 
\begin{quoting}
    ``\textit{The new HR zone feature finally lets me see and show my effort throughout the run, without having to tap into the activity, and scroll down to see Strava’s graphs. I also like seeing the intensity overlaid on top of the duration of the run as well. Strava tells you how much \% of a run is in each zone, but the FITVis graph makes the data more interesting to look [at] with both the colour and journey mapping.}'' (P03-J)
\end{quoting}
However, some aspects of FITVis were not intuitive to everybody, requiring some explanation and familiarity to understand. The relative intensity feature is computed independently for each activity, so even an easy activity will have moments that were most intense, but some participants interpreted relative intensity as absolute, and talked about how it showed them that some activities were easier than others. Participants also mentioned that the time encoding took time to understand: 
\begin{quoting}
    ``\textit{My friend said the ring design could be a little confusing as people don't know it refers to the clock.}'' (P05-J)
\end{quoting}

Participants enjoyed sharing FITVis visualizations, especially for the non-route activities which do not have front-facing visualizations by default that we designed FITVis for:
\begin{quoting}
    ``\textit{I do find a more descriptive understanding of my workout to be nice to see rather than people having to read all the Strava stats.}'' (P04-J)
\end{quoting}
\thomas{Given the stated goal of addressing non-route-based sports, this seems like a pretty important point and I'm not sure it is currently elevated enough - maybe it's the case there's only 1 quote about this? But I would consider trying to amplify this point a little? Currently you have 2 quite long quotes from p2 and 6 about how it represents their runs better than the routes but only this short one for non-map-based stuff.}
Some participants mentioned that they got positive comments from those who viewed the visualizations. However, most of the comments were high-level, for example describing it as ``cool,'' rather than delving into lower-level details. This high-level focus reflects the FDVS paper's finding that visualizations in fitness posts are often used just to provide proof that an activity was real \cite{solen2026just}. Participants mentioned that FITVis visualizations added novelty to their posts, as well as social value, as their inclusion provided a point of conversation with friends, especially when those friends were also using FITVis and they could compare. Some participants stated that they would be more likely to post their non-location-enabled activities with FITVis as the visualization makes these posts more interesting.\thomas{This final point here seems super important and that it should have a quote with it if you have one to exemplify this.}
\thomas{I guess you do go on to emphasise this a bit more in 5.3.1}

The sentiment around FITVis was very positive, and many of the participants' statements aligned with our design goals. The most common request from participants was to make FITVis further integrated with Strava, so that it would always automatically post, and some participants asked if they could continue using FITVis after the study and if they could share it with others.\thomas{Last point here about people wanting to use it is also super strong! Probably ok as it is but would also consider trying to amplify/add a quote too.}

\subsection{The Value of Alignment}

From our data, we identified one recurring theme: alignment. We had designed FITVis to support the visualization of fitness activities through its encodings and radial layout and had provided customization options so that users could further improve the aesthetics and clarity of their designs. However, we had not anticipated the value of the alignment between the visualization design and the experience of doing the activity. We describe how visualization design can support this alignment through visual encodings and customization, and how it may trigger real-world behaviour change.

\subsubsection{Visual Encodings}

The intensity visualizations of FITVis filled a very specific gap for our participants: visualization for fitness activities without location data or with uninteresting location data. It fit this gap by aligning with participants' experiences during activities, sometimes even for location-enabled activities that already had default visualizations: 
\begin{quoting}
    ``\textit{I was able to see a better overall picture of my whole run. There was a section of my run that overlapped with itself on the map [...]. I would say it’s a more accurate depiction of the length of my activity than just looking at the map or the interval splits.}'' (P02-J)
\end{quoting}
\thomas{candidate to shorten if looking for more space (remove parenthetical)}
P06 described how FITVis was better at showing the time component of the activity:
\begin{quoting}
    ``\textit{It sort of maps better to the sections of my run, than the linear graph does. It’s the fact that it’s based on the time, right? I can better visualize, 10 minutes into my run, I was here, and this was my intensity versus [...] the line graph thing.}'' (P06-I)
\end{quoting}
We found three properties of fitness activities that led to an increased interest in using visualizations of intensity and time in fitness data posts: a lack of interesting existing visuals, a high variation in intensity, and an emphasis on performance.

\noindent\textbf{Lack of interesting visuals}: One reason that FITVis was useful was the common lack of interesting existing visuals. Existing platforms generate very limited types of front-facing visualizations for activities without location data\thomas{I know we probably don't have space for another figure, but I'm left wishing we could include an example of a run activity compared to an activity with no vis just to emphasise this}, whereas FITVis functions for any sport, increasing its value:
\begin{quoting}
    ``\textit{It’s nice to have a visualization alongside an activity that does not have a route. I usually do not post my Pilates workouts on Strava because I find them kind of boring. The visualization makes the post more interesting for sure.}'' (P03-J)
\end{quoting}
Our participants even mentioned cases where FITVis was useful for activities that did have location data, both out of a general desire to have multiple visualizations to choose from and to provide more interesting and experientially-aligned visualizations in specific cases. For example, participants mentioned multiple cases where they would prefer an intensity visualization over a route map for running activities. Intensity visualizations provide a sense that the individual really did an activity without revealing location information, which supports some participants with safety concerns. However, participants also noted that, while sharing location may be dangerous, sharing aspects of their data that they typically keep private, like heart rate, may also feel like a breach of privacy. 

Another running activity that FITVis was useful for was track runs. Route maps for track runs typically take the oval shape of a running track, and some participants found that visual uninteresting and unrepresentative of their activity, which may have been more complex than it appeared on the map. Similarly, participants found FITVis useful for routes they run regularly, as intensity may differ and reveal different experiences despite a consistent route. Finally, participants mentioned scenarios where they had taken photos during their activity, and that they preferred posting photos over the FITVis visualization. This finding aligns with some previous work on social media that describes how the inclusion of photos increases engagement with posts \cite{lowe2018thumbs}.

\noindent\textbf{High variation in intensity}: Participants also found FITVis to be more valuable for activities with high intensity variation; its value was dependent on sport, with some activities like high intensity interval training (HIIT) intentionally varying intensity and others like a yoga class having consistent intensity. When the intensity variation is high, the variation in the visualization becomes more dramatic and interesting to post. Also, popular recording devices such as wrist-based heart rate monitors are inaccurate \cite{solen2026just}, meaning that changes in the data and visualization may not be representative of any noticeable intensity change during the activity. High intensity variation overcomes this limitation and leads to visualizations that align better with peoples' experiences. Finally, some activities with routes have uninteresting route maps but interesting intensity variation. For example, track runs, sprinting sessions, and city runs with pauses at stop lights all tend to have clear points where the user slowed down, paused, or took a break, resulting in a more interesting visualization.

\noindent\textbf{Emphasis on performance}:Similarly, we found that participants viewed FITVis as more valuable when performance was an important aspect of the activity they had completed. For activities where they were not focused on performance, such as casual walks focused on the social experience and dance classes focused on technique, intensity typically did not rise much and participants did not value the FITVis visualization: 
\begin{quoting}
    ``\textit{Maybe because the dance class intensity didn't get as high, I didn't find this visualization very interesting.}'' (P11-J)
\end{quoting}

While FITVis, unsurprisingly, does not align with all types of fitness activities, its base encodings centred around intensity and time do align with those activities which have each of these three properties, and it fills a significant portion of the gap left by the location-based visualizations popular in Strava and similar tools.

\subsubsection{Customization}

Study participants had clear preferences for their FITVis visualization design. Some design choices, such as some colour schemes and fonts, were near-universally preferred over others. Sometimes, design choices depended on alignment with an aspect of the activity, such as the sport:
\begin{quoting}
    ``\textit{I felt like I generally preferred the traffic one for sports just because I wanted to see the contrast between low, medium, high. And then for running, I liked the heat one, since, right now, as I’m training, I want to stay in that blue, so it’s nice to see it mostly all blue.}'' (P03-I)
\end{quoting}
Target platform also impacted design choices, with some participants describing photo backgrounds as most useful for posting outside of Strava, for example on Instagram. Design preferences were not static; they changed over time. Participants gradually explored different designs as they became familiar with FITVis, with some mentioning settling into a consistent design over time:
\begin{quoting}
    ``\textit{The first few posts, I was doing a lot of clicking on the different options and seeing how it looked, and then eventually I just stopped doing that. I just, whatever I had converged on, I just kept posting the same version. Yeah, I had stopped experimenting}'' (P01-I)
\end{quoting}
However, even those who settled into a certain design did occasionally change the styling to reduce boredom and maintain novelty.
\thomas{Consider a quote here, or pointing to a specific example in figure 3 - I know you describe it a bit more below too}

Figure~\ref{fig:timelines} shows how participant choices for the two most heavily discussed options, metric and colour scheme, changed over time. P04 used a consistent metric and colour scheme in nearly every submission. P02 and P12 settled on an early style and used it until later in the diary study, perhaps when they explored the V2 features or felt they wanted to change it to decrease boredom. P03 primarily switches back and forth between two colour schemes, based on which sport she did, as she mentioned in the followup interview. P08 used the relative intensity metric in every legible screenshot, but changed the colour scheme frequently. P07 used the traffic colour scheme throughout the diary study, but switched to near exclusive use of the heart rate zones metric after it was released. P13 changed the colour scheme often in the first half of the diary study, but used the same one for their final six posts. In terms of overall customization choices, P03, P06, P08, P09, P10, and P11 never used the same style choices twice in a row, while P12 often opted not to change any styles. Together, these differences in patterns reveal differences in preferences, aesthetic features, and effort level between different individuals.

We also observed customization differences between participants. Different participants settled into different font and colour scheme choices. Some participants mentioned that they liked seeing the line spiral inwards for their visualizations, especially since spiralling indicated that the activity was longer than an hour, which participants said provided a sense of achievement. Others preferred when the line did not spiral, typically for aesthetic reasons, leading them to sometimes choose the hour hand option that makes a full circle require a twelve hour long activity, just to stop the spiralling. One participant requested an option that made a full circle equal to four hours, so that they could stop the line from spiralling without making the line too small. We also observed disagreement on the ideal granularity of data, with some participants wanting many categorical bins or even a continuous encoding of intensity and others liking the three or five options we had implemented in FITVis. Finally, some participants wanted many styling options, while others wanted a simpler interface with fewer options.

Overall, we found that the customization options in FITVis were appreciated by users. Customization led to increased novelty, with participants choosing different options over time to keep their posts from feeling stale. Customization also supported alignment with \nuke{identity and }experience, allowing participants to represent themselves using style options and match their designs with their different activities. This increase to novelty and alignment with user mental models increased participants' desire to share and satisfaction.

\subsubsection{Personal Analysis and Behaviour Change}

While we were primarily focused on studying how people used FITVis for sharing visualizations in posts, many of our participants mentioned using FITVis for personal analysis as well. Many participants, when thinking about specific FITVis visualizations they had posted, discussed recollections of their activities, describing what happened at different times and how that aligned with the visual encodings. Participants said that they enjoyed using FITVis as it enabled them to explore different representations of their data. Some of our participants used FITVis to generate visualizations of multiple activities in order to compare them, and multiple requested an option to start the lines at the top of the circle rather than at the position associated with the start time to better facilitate comparison. Some participants compared FITVis' analysis capabilities with dedicated analysis platforms that they used to analyze their activities, a scenario where FITVis performed less favourably.

FITVis' features for supporting alignment with experience caused some participants to consider changing their behaviour. P07 mentioned that the image background feature made him consider taking more photos during activities so that he could align his visualizations with his experience even further. Some mentioned that using FITVis impacted their sharing practices. One participant described how it influenced them to pause their watch more when they saw how many stop lights they stopped at, and others mentioned that they may post more non-location-enabled activities with FITVis. In some cases FITVis even impacted participants' activity choices. P06 described how seeing her pauses due to stop lights caused her to think about alternative routes:
\begin{quoting}
    ``\textit{[I am] thinking about the routes I’m going to take in the future, if I want to, you know, optimize them, and I might go on the seawall instead where there’s no stop signs.}'' (P06-I)
\end{quoting}
P01 liked the look of the spirals so much that it made her want to do longer activities:
\begin{quoting}
    ``\textit{I love when there’s more spirals, so like, I might be tempted to make my workout longer, because if it was more than an hour, it kind of circled around, and so I liked that. You know, if you want to do, like, 45 minutes, it’s kind of boring. It’s just like a curve, you know.}'' (P01-I)
\end{quoting}

Our participants described analyzing their own data in FITVis to assess what others would see. They wanted the visualizations to align with their experience of the activity while also displaying themselves favourably, and they customized the visualization to support these goals. In some cases, participants considered changing their behaviour in order to produce a more satisfying visualization by either increasing alignment with \nuke{identity or }experience or creating a more favourable representation.

%%%%%%%%%%%%%%%%%%%%%%%%%%%%%%%%%%%%%%%%%%%%%%%%%%%%%%%%%%%%%%%%%%%%%%%%%%%%%%%%%%
\section{Discussion}

We discuss additional interesting observations from our study data and potential areas for future work.

\subsection{Experience and Mental Model Alignment}

The importance of the properties that made FITVis valuable, participant customization choices and reasoning, and the potential impact of FITVis on real-world behaviour all point to the importance of aligning shareable visualizations with the sharer's experience. In many cases, route maps align well for peoples' activities. Location, distance, and route are aspects of running, cycling, hiking, and other route-based sports that people tend to share in conversation, and route maps are the canonical idiom for fitness data sharing because of their emphasis on apps like Strava. However, route maps do not always align, and FITVis can address some of those gaps. Often, intensity over time is a key aspect of an activity, like in HIIT or group sports, where the variation in intensity shows when a person was active versus when they were resting. We found that, in many cases where route visualizations did not meet participants' goals, FITVis was more successful in aligning with peoples' experiences: the visual encodings aligned with participants' experiences, could be modified to \nuke{align with their identities and }further align with their experiences, and participants were provided with the sense of achievement through using FITVis. We also make observations that show that FITVis, despite being designed to support sharing, not personal analysis, has the potential to impact user behaviour. However, FITVis does not align with every possible activity. Some individuals described FITVis as less relevant for certain types of activities like low-intensity exercises, social fitness activities, and and activities where heart rate, speed, and cadence do not reveal intensity changes like in weightlifting.
\thomas{Maybe a personal preference thing, but I think explicitly signposting when you are talking about results from the study by providing a reference back to an earlier subsection can be v helpful for a reader. E.g. ``has the potential to impact user behaviour (\textbf{5.3.3})"}\mara{I think if we did that these paragraphs would be riddled with those references. I also avoid parentheses because I think they're jarring and it would be tedious to make them all flow with the writing.}

Alignment with experience \nuke{and identity }is a crucial aspect of shareable fitness visualizations, and it was why FITVis worked well for some activities but not all. For example, we observed P10 use external software to further customize a FITVis visualization, as shown in Figure~\ref{fig:teaser}-F, implying that the options in FITVis did not fully meet his needs. The activity that he annotated the visualization for was a full-day hike, and he added images, text, emojis, stickers, and a clock face to improve the representation. We suggest that FITVis did not fully align with P10's experience or mental model of the activity, and that he added the annotations to increase alignment. We call for more probes into fitness data sharing to investigate visualizations for activities that we found FITVis did not align with: those focused on the social aspects like walks with friends, those focused on non-fitness aspects of the experience like hikes with views, and those which current technology struggles to capture data for like weightlifting. We also call for more research into how shareable fitness visualizations influence user behaviour. While we only identified a few cases of potential behaviour change, we did not specifically aim to study that aspect of user behaviour in this project; it may be more widespread amongst fitness data sharers.

Although our study covered \textit{fitness} visualization sharing in specific, we conjecture that our findings and the behaviours we observed may hold for shareable visualizations more generally. While Strava and other fitness data sharing platforms have niche communities, they share many aspects with broader social media such as the impact on self esteem and the drive for viewer interaction \cite{franken2023kudos, couture2021reflections, evgenieva2024strava}, and these similarities may indicate that other aspects of the platforms, the users, and how the users interact with the platforms may be transferable. Based on this conjecture, we call for more research into alignment in shareable visualizations, investigating what information people find most relevant for sharing, what idioms align with peoples' experiences, and whether people have different preferences. Further, we call for designers to be careful about changing behaviour in unintended ways through shareable visualization design, for example by reinforcing social pressures experienced by users, as we observed with participants wanting to change their activities to hide the moments of rest.

\subsection{Community Perspectives}

Despite not aiming to study viewer perspectives and community saturation, three of our participants were coincidentally already connected on Strava. Due to these connections, we have a small amount of data on viewing and community sharing, as these participants described their thoughts when seeing each others' visualizations. They primarily made comparisons between themselves and others, mostly focused on comparing apparent effort level: 
\begin{quoting}
    ``\textit{It showed me my place accurately because I've not ran in a few weeks. At first I felt deflated that my run was all red, but then I saw so was my really fit [friend's] run, then I felt a lot better.}'' (P07-J)
\end{quoting}
They also mentioned how seeing others' visualizations could potentially influence their behaviour, with one participant saying they saw someone else incorporate an image into their FITVis visualization, and that they wanted to try that feature. Future work could further investigate these perspectives, in particular investigating how fitness data visualization sharing tools support comparison between users and how that comparison can influence user behaviour.

%%%%%%%%%%%%%%%%%%%%%%%%%%%%%%%%%%%%%%%%%%%%%%%%%%%%%%%%%%%%%%%%%%%%%%%%%%%%%%%%%%
\section{Conclusion}

In this paper, we studied the sharing of fitness intensity visualizations based on Strava data. We designed and developed FITVis and used it as a technology probe in a three-week diary study. We found that FITVis was successful in meeting our goals, and that much of this success comes from the alignment between FITVis' visualizations and the experiences \nuke{and identities }of the users. The base visual encodings of intensity and time align with how many individuals think about their activities, and the customization options further support this alignment.
We also observed how the creation of visualizations for social sharing can influence behaviour change such that they can produce a visualization they find more satisfying, for example by aligning more with their mental model of their experience.

%%%%%%%%%%%%%%%%%%%%%%%%%%%%%%%%%%%%%%%%%%%%%%%%%%%%%%%%%%%%%%%%%%%%%%%%%%%%%%%%%%
\section*{Acknowledgements}

The development of this paper took place at the UBC Point Grey campus in the City of Vancouver, which sits on the traditional, ancestral, unceded territory of the Musqueam, Squamish, and Tsleil-Waututh First Nations. This work was supported in part by NSERC DG RGPIN-2024-06401. This study was approved by the UBC BREB (H25-01410) and we received informed consent from all participants.
%We thank the members of the UBC InfoVis Group for feedback on the ideas and writeup of this work. 
We thank Ricky Curry, Joe Hilleary, Tia Josephine, Andrew McNutt, Firas Moosvi, Matt Oddo,  Oluwakemi Ola, Ben Shneiderman, and Ryan Smith for feedback on this work. 
Supplemental materials, available at \href{https://github.com/marasolen/fitvis-supplemental}{github.com/marasolen/fitvis-supplemental}, include a summary of each author's contribution, additional design and results figures, our protocols and scripts, our full codebooks containing the codes and themes, and journal entry screenshot codes. FITVis is available as a demo at \href{https://marasolen.github.io/fitvis/}{marasolen.github.io/fitvis} and as open source at \href{https://github.com/marasolen/fitvis}{https://github.com/marasolen/fitvis}. 

% See the supplemental document for a summary of each author's contribution to the project.

%-------------------------------------------------------------------------
% bibtex
\bibliographystyle{eg-alpha-doi}  
\bibliography{main}        

% biblatex with biber
% \printbibliography

\end{document}